\documentclass[10pt,letterpaper]{article}
\usepackage[T1]{fontenc}
\usepackage{lmodern,amsmath,booktabs,graphicx}
\usepackage[margin=0.85in]{geometry}
\usepackage[hidelinks]{hyperref}
\hypersetup{pdftitle={What a KV-Cache Trace Must Preserve for Replay},pdfauthor={Zixin Jia, Chengzhu Zhang, Siwei Chen, Qianyi Zhou, Huixuan Liang}}
\title{What a KV-Cache Trace Must Preserve for Replay}
\author{%
Zixin Jia\textsuperscript{1}\thanks{These authors contributed equally to this work.}%
\quad Chengzhu Zhang\textsuperscript{2}\footnotemark[1]%
\quad Siwei Chen\textsuperscript{1}%
\quad Qianyi Zhou\textsuperscript{3}%
\quad Huixuan Liang\textsuperscript{4}\\[0.45em]
\small \textsuperscript{1}Peking University
\quad \textsuperscript{2}Central University of Finance and Economics\\
\small \textsuperscript{3}University of California, Berkeley
\quad \textsuperscript{4}Tongji University\\
\small Corresponding author: \href{mailto:chase.z.zhang@gmail.com}{chase.z.zhang@gmail.com}}
\date{}
\begin{document}
\maketitle
\begin{abstract}

One parent reference and one fresh-block count per request reconstruct which complete prompt prefixes
share KV-cache identity. Given a fixed touch sequence, corresponding initial state and policy inputs,
this relation preserves serial replay under label-equivariant transitions. Across six public traces,
source and decoded releases agree on aggregate counts and parsed-hole digests in twelve x86 PrefixSim
comparisons, each policy covering 1,113,046 requests and 1,293,782,180 complete-block occurrences. In
two 20,000-request windows, the chronological layout uses 24.7--26.3\% fewer compressed identity bytes
on TraceB and 10.4--10.7\% fewer on Chutes than an exact sorted trie under matched codecs. The size
ordering reverses under zstd on a six-request synthetic fixture. In timestamp LRU replay at 8,192
blocks, widening admission from one to 128 workers raises the served-block hit rate and lowers the
offered-block rate on TraceA, Thinking and FreeInference. In a pilot comparing one-token SGLang
requests with a short-service simulator, client submission and simulator admission orders differ on
FreeInference. On the held-out window, final-page-adjusted aggregate errors stay within 0.36\% while
per-request agreement is 91.13--92.33\%.

\end{abstract}

\section{The identity contract}

A trace publisher can retain a stream of positional IDs or store a smaller identity payload whose
reader rebuilds a prefix dictionary. The choice concerns the trace representation. Concurrent replay
also requires an execution schedule.

Chronological encoding here means encoding in file order, which can differ from arrival order. A trace
can describe each request's complete prefix path with the deepest node already seen and the number of
new blocks after it. Two occurrences represent the same cache object when their paths from the root
agree through that depth. Equal block symbols after different histories need separate nodes. This
relation includes nodes beyond a residency hole because later requests may reuse them. Each request
contains $\lfloor\mathrm{input\ tokens}/16\rfloor$ complete blocks for this study. Each trace has its
own label namespace.

\begin{figure}[htbp]
\centering
\includegraphics[width=0.82\linewidth]{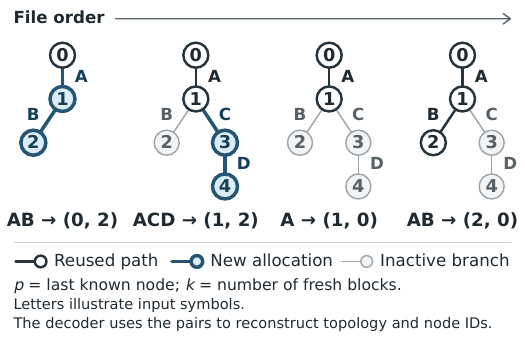}
\caption{Chronological encoding of four requests. Each $(p,k)$ pair identifies the shared prefix
by its terminal node $p$ and gives the number $k$ of new nodes to append.}
\label{fig:trace-encoding}
\end{figure}

\textbf{Chronological encoding.} Start with a root numbered zero. For each request in file order, walk
the known trie and emit $(p,k)$, the last known node and remaining path length. Once an edge is
absent, every deeper node on that path is new. Assign those $k$ nodes consecutive labels in path
order. The decoder follows parents from $p$ to recover the known path, then appends $k$ new nodes with
the same assignment. A repeat and a strict prefix can both have $k=0$. An empty request emits (0, 0).
The paths $AB,ACD,A,AB$ emit (0, 2), (1, 2), (1, 0), (2, 0) (Figure~\ref{fig:trace-encoding}).
Induction on requests shows that each
step reuses exactly the known prefix nodes and assigns new labels to exactly the fresh nodes. The
decoder therefore preserves the equality relation over all ordered block occurrences.

\textbf{Serial replay under renaming.} Let $\sigma$ be the bijection induced by matching corresponding
occurrences on the set of identities touched by the trace. Assume a cold cache or that $\sigma$
extends to a bijection on every identity in relevant initial state, including untouched resident nodes
and ghost entries. Match both initial states under that extension, including residency, pins and
policy queues. Use the same ordered touches and request boundaries, capacity, and policy inputs such
as time, sizes, next-use annotations or coupled random choices when applicable. Require every
transition to commute with $\sigma$, including insertion, lookup, pinning, unpinning, bookkeeping and
victim selection. Trace-derived tie-breaking such as first-touch order is invariant under renaming.
Arbitrary numeric label tie-breaks can change under renaming. From corresponding pre-states,
equivariance gives corresponding post-states and maps each victim under $\sigma$. Induction gives
equal hit and hole outcomes and corresponding victim sequences. An implementation that consults raw
labels or native next-use fields can still match on a particular pair of inputs.

\textbf{Relation to existing formats.} PrefixSim already interns positional nodes and stores
positional IDs and next-use deltas per occurrence in native LCP \cite{ref1}. Liu, Yu and Yang
contribute production traces and report aggregate PrefixSim hit ratios close to vLLM. Their
concurrency sensitivity experiment rescales session arrivals at fixed capacity \cite{ref2}. We hold
offered arrivals fixed and vary worker width to isolate the effect of the admission rule, and we
compare match depths per request as well as in aggregate. Chronological encoding stores topology and
carries request metadata in a separate section. Native LCP readers can stream occurrence IDs and let a
policy read the stored next-use fields directly. The chronological reader retains a growing parent
table to recover IDs. A reverse pass over a fixed occurrence order can reconstruct next-use positions
when a policy needs them. Our sorted comparator uses lexicographic common-prefix coding, an
established approach to string dictionaries \cite{ref3}. It stores the common depth with the previous
distinct path, the fresh suffix length, and a terminal ordinal per chronological request. Both layouts
preserve topology while omitting original edge symbols.

\section{Representation and compression}

We study four two-hour Bailian JSONL traces \cite{ref4} and two native positional releases
\cite{ref5,ref1}. FreeInference covers seven observed days with normalized offsets near days 170--177.
We use the archived Chutes input in release order for identity and strict serial replay. Chutes is
excluded from the timestamp experiments. The full-trace timestamp experiments use the other five
traces.

\textbf{Paired same-codec study.} The protocol specifies the first 20,000 file-order requests of
TraceB and Chutes, historically the largest and smallest implementation gaps, respectively. The
windows have 18,734 and 15,791 distinct paths and 1,080,914 and 24,866,160 complete-block occurrences.
These previously studied sources estimate a within-window layout effect under fixed compression, with
no sampling interval across workloads.

The chronological stream uses $8N$ raw bytes for $N$ requests. The sorted stream uses $4(1+2D+N)$
bytes for $D$ distinct paths, including the count. In these layouts the chronological stream is
smaller before compression exactly when $N<2D+1$. The sorted layout amortizes its path table when full
paths repeat frequently. Its encoder sorts the original complete symbol paths lexicographically, with
a strict prefix ordered before its extension. We use one compressed stream per layout and codec, zstd
1.5.7 at level 8 with long-distance matching and checksum or zlib 1.3.1 at level 6. We exclude
envelope and metadata bytes. Both original files carry identical normalized request records. We decode
both layouts, check request metadata and boundaries, and compare each path to its source under a
bidirectional label map. Both recompressions round-trip to original raw bytes, and the original codec
choice reproduces the stored payload byte for byte. The six-request fixture exercises an empty
request, a repeat, a strict prefix, branches and sharing across a frame boundary.

\begin{table}[htbp]\centering\small\setlength{\tabcolsep}{4pt}

\caption{Paired identity bytes. $\Delta$ is chronological minus sorted, with percentages relative to
sorted. Original codecs pair chronological zstd with sorted zlib. The fixture contains five distinct
paths.}

\label{tab:1}

\begin{tabular}{llrrrr}\toprule
Input & Setting & Chronological & Sorted & $\Delta$ (B) & $\Delta$ (\%)\\\midrule
Synthetic & Raw & 48 & 68 & -20 & -29.41\% \\
 & zstd & 46 & 43 & +3 & +6.98\% \\
 & zlib & 22 & 26 & -4 & -15.38\% \\
 & Original~codecs & 46 & 26 & +20 & +76.92\% \\
TraceB & Raw & 160,000 & 229,876 & -69,876 & -30.40\% \\
 & zstd & 53,010 & 70,412 & -17,402 & -24.71\% \\
 & zlib & 53,199 & 72,174 & -18,975 & -26.29\% \\
 & Original~codecs & 53,010 & 72,174 & -19,164 & -26.55\% \\
Chutes & Raw & 160,000 & 206,332 & -46,332 & -22.46\% \\
 & zstd & 78,592 & 87,732 & -9,140 & -10.42\% \\
 & zlib & 76,836 & 86,077 & -9,241 & -10.74\% \\
 & Original~codecs & 78,592 & 86,077 & -7,485 & -8.70\% \\
\bottomrule\end{tabular}\end{table}

The layout advantage survives both codec controls on both windows, with a larger reduction on TraceB
(Table 1). The zstd reversal on the fixture shows that a shorter raw stream can compress to more
bytes. The size claims apply to these windows and settings.

\textbf{Full-trace implementation comparison.} The 5.5--25.3\% full-trace identity gap in Table 2
combines layout and codec choices. The full chronological files include metadata and a 13-byte
envelope. They are 10.4\% of the 75,971,550-byte FreeInference file and 5.5\% of the 232,300,659-byte
Chutes file. For Bailian, the 0.36--1.69\% ratios use a native-equivalent denominator of 16 bytes per
complete-block occurrence, approximating the uncompressed native block-record section. The Bailian
sources are JSONL.

\begin{table}[htbp]\centering\small\setlength{\tabcolsep}{4pt}

\caption{Full traces. Occurrences come from strict replay records. Payload sizes compare the original
codec configurations. Full bytes and wall seconds come from chronological encoding statistics.}

\label{tab:2}

\begin{tabular}{lrrrrrr}\toprule
& & Complete-block & \multicolumn{2}{c}{Identity bytes} & Full & Encode \\ Trace & Requests & occurrences & Chronological & Sorted & bytes & (s)\\\midrule
TraceA & 43,058 & 6,253,601 & 152,603 & 196,956 & 861,537 & 3.88 \\
TraceB & 172,800 & 9,794,201 & 470,513 & 629,698 & 2,646,006 & 8.54 \\
Thinking & 10,812 & 3,213,858 & 33,972 & 41,393 & 198,603 & 2.05 \\
Coder & 43,011 & 15,430,698 & 179,794 & 224,896 & 885,298 & 9.76 \\
FreeInference & 327,548 & 655,931,651 & 1,116,367 & 1,423,535 & 7,884,523 & 19.03 \\
Chutes & 515,817 & 603,158,171 & 1,895,745 & 2,007,006 & 12,675,585 & 20.56 \\
\bottomrule\end{tabular}\end{table}

The staged FreeInference encoder record gives 19.03 s wall time (18.97 s in its timed core). The
aggregate \texttt{paper-numbers.json} lists 13.84 s and a higher block count, so we use the
run-specific record. Chutes encoding summaries report 603,642,254 blocks, while both strict arms
record 603,158,171 complete-block occurrences. In the paired Chutes window the encoder status line
also counts more stored records than the complete-block census. We use strict records for the replay
denominator and the encoding records for sizes and elapsed times. Native metadata and encoder status
may include a trailing partial block. The emitted identity paths and both replay denominators use
$\lfloor\mathrm{input\ tokens}/16\rfloor$.

\section{Serial replay and identity across frames}

\textbf{Full-scale replay evidence.} We audit archived comparisons of source paths and chronological
decodes for all six traces. Those runs used the verifier-enabled strict PrefixSim x86 build at 16,384
blocks, using LRU and strict-pinned S3-FIFO. Bailian source arms start from JSONL interning and native
arms from positional files. The adapter preserves request order and checks that capacity can hold the
longest prompt. The twelve pairs agree on requests, complete blocks, hits, aggregate evictions, served
records and the parsed-hole digest. Per policy this covers 1,113,046 requests and 1,293,782,180
complete-block occurrences. Table 3 reports the rates for this configuration.

\begin{table}[htbp]\centering\small\setlength{\tabcolsep}{4pt}

\caption{Strict x86 replay at 16,384 blocks. Source and decoded paths share each rate.}

\label{tab:3}

\begin{tabular}{lrr}\toprule
Trace & LRU & Strict-pinned S3-FIFO\\\midrule
TraceA & 0.1563 & 0.1724 \\
TraceB & 0.4116 & 0.4996 \\
Thinking & 0.3664 & 0.3593 \\
Coder & 0.3376 & 0.3611 \\
FreeInference & 0.6112 & 0.6189 \\
Chutes & 0.6351 & 0.5897 \\
\bottomrule\end{tabular}\end{table}

The digest is an FNV-style 64-bit rolling hash. In log order it feeds each parsed hole's offset and
length, then the first-hole offset or $-1$ and the total hole length for the record. Each integer is
fed as eight little-endian bytes with XOR followed by multiplication by 1099511628211 modulo $2^{64}$,
starting at 1469598103934665603. Request labels and raw log bytes are outside the digest. Agreement
supports equality of parsed structure and derived hits within this check's resolution. The Bailian
source interning and chronological decoding assign the same first-appearance labels. These pairs test
representation fidelity under that canonical labeling. The staged records lack full hole logs and
SHA-256 values for these runs. A separate historical campaign reports complete hole-file SHA-256
checks. The staged aggregate evictions give no empirical check of victim order or identity.

\textbf{Frame boundaries and memory.} Zstd frames every 10,000 requests with one shared node space
cost 0.3--10.3\% more identity bytes than a single stream across the six traces. Continuous labels
preserve identity and carry the growing parent table across frames. Compared with native LCP, this
saves disk and transfer bytes in the two positional releases while requiring reader memory for that
table in addition to replay policy state. Standalone dictionary resets save 0.3--4.8\% in the same
comparison. Reusing numeric labels directly can falsely merge distinct nodes across segments.
Namespacing each segment loses actual cross-segment sharing. An archival TraceA pilot describes replay
discrepancies for both strict policies under segmentation. The paired outputs for that pilot are
unavailable in the staged evidence.

For $U$ non-root nodes the reader's live parent entries take $4(U+1)$ bytes including the root. The
archived encoder statistics count 39,316,454 nodes for FreeInference and 139,173,477 for Chutes. Ideal
reader parent arrays are 150.0 and 530.9 MiB. The measured encoder dictionary allocations in those
records are 158,313,472 and 558,075,220 bytes (151.0 and 532.2 MiB). A separate synthetic stress run
with ten million requests exercises 365,636,311 nodes, with 48.7 MB of identity payload.

\textbf{Identity age on FreeInference.} The age tool measures from the creator's completion to the
touching request's arrival, counting fresh nodes separately. During the seven observed days,
31,774,087 of 655,931,651 occurrences (4.84\%) touch nodes aged at least 24 hours. After the first
arrival-day bin, each bin has roughly 3.5--8.3\% such occurrences. Bins use a duration threshold of 24
hours within each arrival day. These are observed-window identity ages with creation histories
truncated at first observation.

\section{Concurrent replay requires a schedule}

The simulator looks up the leading resident prefix at admission, pins it and allocates the suffix
while evicting unpinned leaves. The leaf rule keeps the tree prefix-closed, following the precedent of
RadixAttention \cite{ref6}. A successful admission pins its full path until completion. Service
duration is output length divided by the configured rate (40 tokens/s in the width sweep). When worker
slots are full, arrivals wait in FIFO order. Completion ties use request index, and a completion
precedes an arrival at the same simulated time. Once a slot frees, the simulator attempts the first
queued admission at that time before processing the next event, even if another completion has the
same timestamp. If allocation fails during admission, the simulator drops the request and removes its
tentative pins. It retains evictions already performed and bookkeeping changes such as refreshed
recency or frequency. Timestamp mode sorts by arrival and keeps file order for ties. At width one,
requests run one at a time in this order. Simulator file-order serial cells assign arrival times by
record index. Strict-engine serial comparisons use a separate adapter.

\begin{figure}[htbp]
\centering
\includegraphics[width=\linewidth]{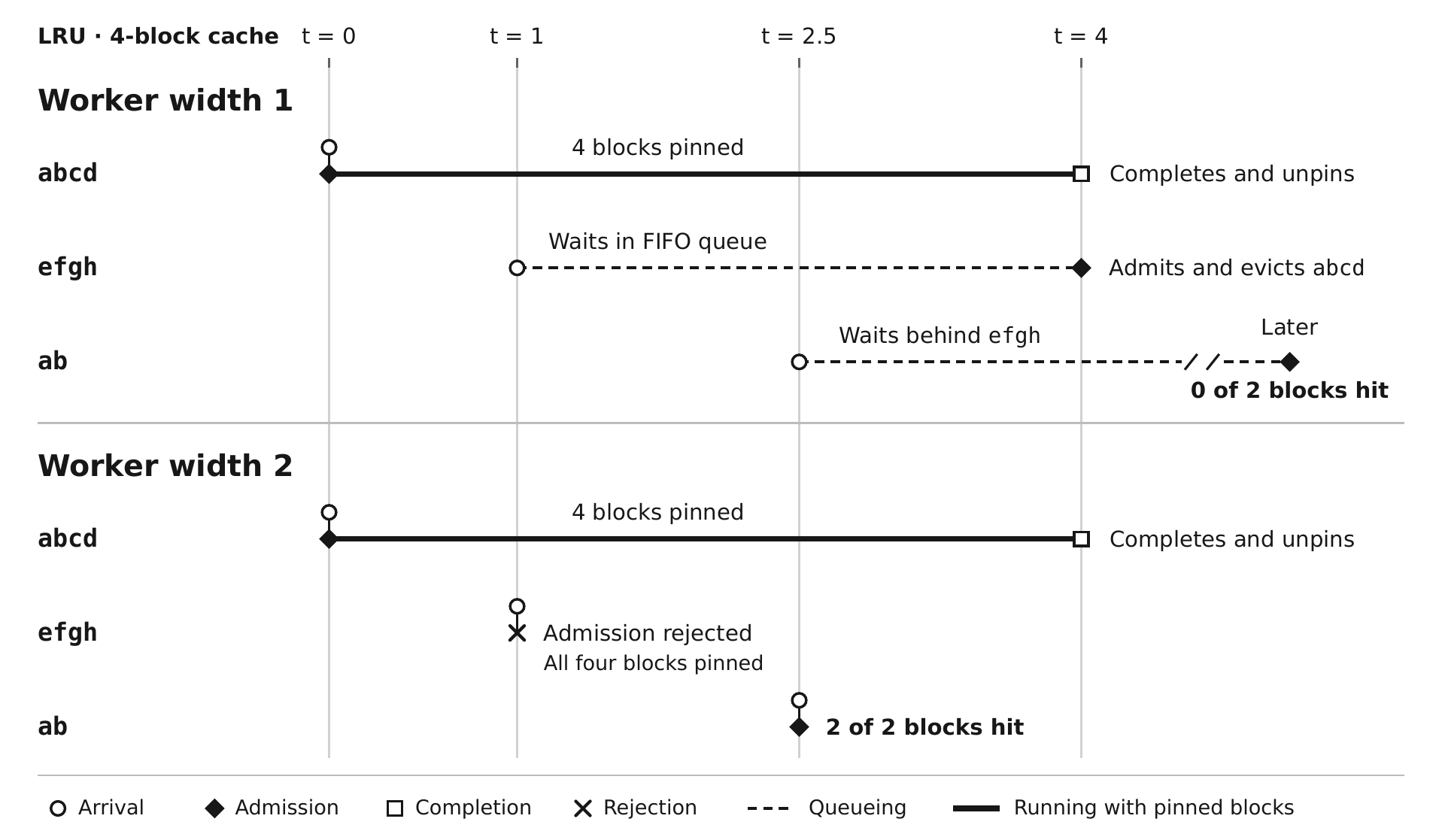}
\caption{The same arrivals under LRU with four cache blocks. Worker width changes when $efgh$
attempts admission and whether $ab$ finds its prefix resident.}
\label{fig:cache-timeline}
\end{figure}

\textbf{Counterexample.} At capacity four with LRU, let $abcd$ arrive at time 0 and complete at 4,
$efgh$ arrive at 1, and $ab$ arrive at 2.5. At width one, $efgh$ waits, then evicts the first path
after it unpins. The last request misses both blocks. At width two, $efgh$ attempts admission against
four pinned blocks and fails. The last request hits both blocks. The runnable fixture holds
timestamps, durations, identity and capacity fixed. The measured triples (served, hits, evictions) are
(3, 0, 6) and (2, 2, 0). A trace of arrivals, paths and output lengths therefore permits different
outcomes with the same replacement policy. The controlled change is width, which changes when a
waiting or arriving request attempts admission (Figure~\ref{fig:cache-timeline}).

\textbf{Full-trace results.} Given $H$ hits, $B_s$ served complete blocks and $B_o$ offered complete
blocks, we report $H/B_s$ and $H/B_o$ alongside the rejected request count and the rejected shares of
requests and blocks. Offered totals use the matching complete-block census. We recompute all 258 cells
of the refreshed matrix, including all 18 FreeInference cells. Their offered denominator drops from
656,240,179 released records to 655,931,651 complete blocks, a difference of 308,528 in each cell. The
served and offered rates then agree in the restored 16,384-block LRU width-one timestamp cell, which
has zero rejections. The cross-platform records needed to establish digest agreement were outside the
staged matrix.

\begin{figure}[htbp]
\centering
\includegraphics[width=\linewidth]{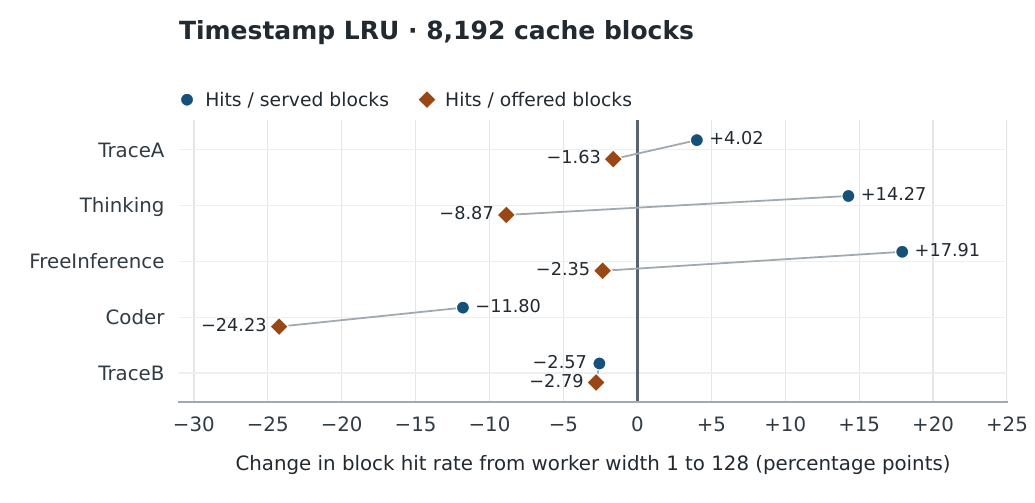}
\caption{Change in served-block and offered-block hit rates from one to 128 workers under
timestamp LRU at 8,192 blocks.}
\label{fig:worker-width-hit-rate}
\end{figure}

At width 128 versus one, TraceA, Thinking and FreeInference have higher served-block rates and lower
offered-block rates (Table~\ref{tab:4} and Figure~\ref{fig:worker-width-hit-rate}).
On Coder and TraceB both rates fall. For Coder, 55.54\% of requests
account for 80.68\% of offered blocks rejected at width 128. The block share determines the gap
between rates through $H/B_o=(H/B_s)(B_s/B_o)$. At width one, the FreeInference LRU cell still rejects
23,143 requests. In this simulator any path longer than 8,192 blocks cannot fit even in an empty
cache. The two denominators describe the simulator's allocation rule. An engine that defers allocation
failure or chunks a prompt would expose a different execution.

\begin{table}[htbp]\centering\small\setlength{\tabcolsep}{4pt}

\caption{Timestamp LRU at 8,192 blocks. $W$ is worker width. The block share counts all complete
blocks of rejected requests.}

\label{tab:4}

\begin{tabular}{lrrrrrr}\toprule
 & & & & \multicolumn{3}{c}{Rejected} \\ Trace & $W$ & $H/B_s$ & $H/B_o$ & Requests & Req. share & Block share\\\midrule
Coder & 1 & 0.2720 & 0.2720 & 0 & 0.00\% & 0.00\% \\
Coder & 128 & 0.1540 & 0.0297 & 23,888 & 55.54\% & 80.68\% \\
FreeInference & 1 & 0.4327 & 0.2651 & 23,143 & 7.07\% & 38.74\% \\
FreeInference & 128 & 0.6118 & 0.2416 & 54,255 & 16.56\% & 60.51\% \\
Thinking & 1 & 0.3172 & 0.3172 & 0 & 0.00\% & 0.00\% \\
Thinking & 128 & 0.4599 & 0.2285 & 2,285 & 21.13\% & 50.32\% \\
TraceA & 1 & 0.1411 & 0.1411 & 0 & 0.00\% & 0.00\% \\
TraceA & 128 & 0.1813 & 0.1248 & 4,798 & 11.14\% & 31.16\% \\
TraceB & 1 & 0.3499 & 0.3499 & 0 & 0.00\% & 0.00\% \\
TraceB & 128 & 0.3242 & 0.3220 & 298 & 0.17\% & 0.68\% \\
\bottomrule\end{tabular}\end{table}

The leaf-constrained S3-FIFO port trails LRU on the four Bailian traces in the 8,192-block timestamp
width sweep. The strict x86 ordering differs on TraceA, TraceB and Coder. Capacity, touch and
admission model and policy implementation differ across experiments. The concurrent port removes a
ghost entry by hash-set iteration when its ghost set exceeds its capacity. The farthest-next-use port
breaks equal-priority victim ties by numeric node label. The serial invariance theorem applies when
all such transitions are label-equivariant. The simulator's farthest-next-use policy picks among
eligible leaves using file-order future positions. Under pinning, prefix closure and admission
failures, this is a heuristic. On Thinking it gives a served rate of 0.2330 in the 8,192-block
width-one file-order arm, below that arm's LRU rate.

\section{SGLang pilot}

We compare single-model SGLang LRU with simulator LRU on a Grace CPU and GB300 system using
Qwen3-0.6B, 16-token pages and a 131,072-token KV pool. The workload reconstructs paths as synthetic
token blocks. The HTTP driver walks extracted rows in file order, waits until each row is due, and
takes a semaphore slot before starting a request thread. It caps client in-flight requests at one or
32. The simulator stable-sorts by arrival time. These settings match nominal load and capacity, while
HTTP dispatch and engine admission can differ from simulator admission even at width one. The engine
generates one token per request. The comparison simulator uses the same block capacity and divides
recorded output lengths by a $10^6$ token/s service rate. TraceA windows contain 2,000 requests each
(file offsets 0 and 20,000). FreeInference windows take 1,500 requests each from offsets 251,000 and
300,000, filtering to 1--1,800 complete blocks and accelerating arrivals by $32\times$. Window 1 is
the calibration slice of each trace and window 2 is the held-out slice.

For each joined request, let $e_i$ be cached tokens divided by 16, $h_i$ simulator hits and $b_i$
complete prompt blocks. The exact fraction counts $e_i=\min(h_i,b_i-1)$, modeling the final page
excluded in this setting. The signed raw aggregate error is $100(\sum_i e_i-\sum_i h_i)/\sum_i h_i$,
before that adjustment. For adjusted aggregate error we replace $h_i$ by $a_i=\min(h_i,b_i-1)$ in both
terms. All eight cells join the intended request count. We regenerated the join from the archived
engine responses and simulator event logs. Every index appears once per side and prompt block counts
agree for every joined index. Client submission offsets have 100 $\mu$s resolution and no ties in
these records. Comparing their order with the simulator admission sequence gives zero differing
positions in TraceA. FreeInference differs at 600 of 1,500 positions in window 1 and 783 of 1,500 in
window 2, at each nominal width. The logs record client submissions and cannot establish engine
admission order or isolate the source of depth errors.

On held-out FreeInference, 115 and 133 of 1,500 requests disagree at widths one and 32 (7.67\% and
8.87\%). Under the same final-page rule, aggregate engine totals are only 0.29\% and 0.36\% lower than
the respective simulator totals. The raw aggregate errors stay within 0.37\% in absolute value. The
held-out slice differs in request mix and arrival density. Scheduling, prefill interleaving and page
accounting are hypotheses for residual disagreement. The pilot varies none of these factors
independently, and supports claims only for the tested one-token setting.

\begin{table}[htbp]\centering\small\setlength{\tabcolsep}{4pt}

\caption{Engine pilot. Exact match uses the final-page adjustment. The error columns compare engine
hits to raw and final-page-adjusted simulator totals.}

\label{tab:5}

\begin{tabular}{lrrrrrrrrr}\toprule
Trace & Win. & $W$ & Joined & Exact & Engine & Raw sim. & Adj. sim. & Raw err. & Adj. err.\\\midrule
TraceA & 1 & 1 & 2,000 & 99.15\% & 46,166 & 46,354 & 46,336 & -0.41\% & -0.37\% \\
TraceA & 1 & 32 & 2,000 & 98.80\% & 46,255 & 46,354 & 46,336 & -0.21\% & -0.17\% \\
TraceA & 2 & 1 & 2,000 & 99.40\% & 39,477 & 39,470 & 39,458 & +0.02\% & +0.05\% \\
TraceA & 2 & 32 & 2,000 & 99.35\% & 39,446 & 39,470 & 39,458 & -0.06\% & -0.03\% \\
FreeInference & 1 & 1 & 1,500 & 98.73\% & 868,846 & 872,369 & 872,145 & -0.40\% & -0.38\% \\
FreeInference & 1 & 32 & 1,500 & 98.40\% & 868,711 & 872,369 & 872,145 & -0.42\% & -0.39\% \\
FreeInference & 2 & 1 & 1,500 & 92.33\% & 447,900 & 449,211 & 449,185 & -0.29\% & -0.29\% \\
FreeInference & 2 & 32 & 1,500 & 91.13\% & 447,570 & 449,211 & 449,185 & -0.37\% & -0.36\% \\
\bottomrule\end{tabular}\end{table}

\section{Scope and reproducibility}

The serial contract specifies equality up to relabeling for a fixed execution and corresponding policy
inputs. For concurrent experiments an execution record would have to resolve the order of
cache-affecting events, including failed attempts that mutate state, pin lifetimes and any
within-request interleaving the implementation exposes. The counterexample establishes a missing input
and leaves open which event fields suffice for a particular engine and how much collecting and storing
them would cost. Relabeling suppresses standalone edge equality while path lengths, sharing and timing
remain visible. This provides no formal privacy guarantee.

The held-out engine comparison shows that close aggregate agreement can coexist with different request
orders and substantial per-request mismatch under the two replay protocols. The archive does not
identify the cause of the depth discrepancies.

The companion repository at
\href{https://github.com/zixinzenith/kv-cache-replay/tree/68333c32786af374c0ab5d43bc4558df20f9fb86}{\texttt{github.com/zixinzenith/kv-cache-replay} (commit \texttt{68333c3})}
identifies all six public trace files by revision and SHA-256 and links to the
PrefixSim format specification. Its CPU commands independently recompute the
TraceB window sizes in Table~1 and the Bailian complete-block counts in
Table~2. A separate arithmetic check uses the published Table~5 totals.
The exact verifier-enabled x86 build and original run records are unavailable
in this release, so these commands do not reproduce the twelve strict replay
comparisons, the concurrent simulator matrix, or the request-level engine joins.


\begin{thebibliography}{9}

\bibitem{ref1} cacheMon.
\href{https://github.com/cacheMon/PrefixSim/blob/160d5f81724dd9ec28b10d6abb64615e6adbb332/doc/lcp_format.md}{PrefixSim:
The LCP trace format}. Format specification, revision 160d5f8, 2026.

\bibitem{ref2} Yiyu Liu, Minlan Yu, and Juncheng Yang. \href{https://arxiv.org/abs/2609.28870v3}{When
fancy eviction fails: Rethinking cache replacement for LLM prefix reuse}. arXiv:2609.28870, 2026.

\bibitem{ref3} Paolo Ferragina, Mariagiovanna Rotundo, and Giorgio Vinciguerra.
\href{https://www.iris.sssup.it/retrieve/45115ab3-237a-406d-b020-b8eebbd252c7/Spire_paper_Patricia_Trie__Rotundo_sottomesso_SPIRE.pdf}{Engineering
a textbook approach to index massive string dictionaries}. SPIRE, 2023.

\bibitem{ref4} Alibaba.
\href{https://github.com/alibaba-edu/qwen-bailian-usagetraces-anon/tree/5f7439c51ec248a0c585f7d90a41a6f57773b912}{Qwen
Bailian anonymized usage traces}. Public release, revision 5f7439c, 2025.

\bibitem{ref5} Harvard MADS Systems Lab.
\href{https://huggingface.co/datasets/harvardMadsys/2026_prefixcache}{Production prefix-cache traces,
FreeInference release}. Hugging Face dataset, harvardMadsys/2026\_prefixcache, 2026.

\bibitem{ref6} Lianmin Zheng, Liangsheng Yin, Zhiqiang Xie, Chuyue Sun, Jeff Huang, Cody Hao Yu, Shiyi
Cao, Christos Kozyrakis, Ion Stoica, Joseph E. Gonzalez, Clark Barrett, and Ying Sheng. SGLang:
Efficient execution of structured language model programs. In Advances in Neural Information
Processing Systems, 2024.

\end{thebibliography}
\end{document}